\documentclass[11pt,a4paper]{article}
\usepackage[utf8]{inputenc}
\usepackage[T1]{fontenc}
\usepackage{amsmath,amssymb,amsthm,bm}
\usepackage[margin=2.4cm]{geometry}
\usepackage{booktabs}
\usepackage{xcolor}
\usepackage[colorlinks=true,linkcolor=blue!50!black,citecolor=blue!50!black,urlcolor=blue!50!black]{hyperref}
\usepackage{authblk}
\usepackage{tikz}

\newcommand{\hodge}{\star}
\newcommand{\Ax}{\mathcal{A}}
\newcommand{\NY}{\mathcal{N}}
\newcommand{\dd}{\mathrm{d}}

\title{Magnetic monopole strings as torsion defects in five dimensions:\\
charge and torsion-flux quantization, and their brane-world realization}
\author{J.M. Romero}
\affil{IFIMAR/CONICET, UNMdP}
\date{}

\begin{document}
\maketitle

\begin{abstract}
In five spacetime dimensions the axial torsion and the Hodge dual $\hodge F$ of an Abelian field strength are both 3-forms, so they
admit a linear, gauge-invariant coupling $\frac\lambda4\,T\cdot\hodge F$: the Nieh--Yan 3-form wedged with $F$. In the resulting
Einstein--Cartan model the Sciama--Kibble equation is solved uniquely by $T=\alpha\hodge F$, so the torsion is sourced by the dual field
strength. Inverting it, $F=-\alpha^{-1}\hodge\Ax$, Maxwell's equations become first-order equations for the torsion. Its exterior
derivative is the electric current, which is the Nieh--Yan density, and its divergence is the magnetic current, carried by the
antisymmetric Riemann--Cartan Ricci tensor. Magnetic monopoles, which are strings in 5D, are therefore torsion defects, and Dirac
quantization becomes a quantization of torsion fluxes. We give an exact magnetic black string dressed with torsion. We then realize the
construction in a Randall--Sundrum brane world on an interval, with constant $\alpha$, where the monopole string ends on the branes as a
point-like monopole. The connection induced on the brane is torsion-free for the photon zero mode, while the 4D Maxwell field is the
antisymmetric part of the extrinsic curvature of the brane, so the 4D monopole equation is Gauss's law for that curvature. The Dirac
integer is the same for the 5D bare, 5D canonical and 4D effective charges, and the torsion-flux quantization carries over to the brane.
Brane currents induce only a contact axial torsion, far below experimental bounds.
\end{abstract}

\section{Introduction}
In Einstein--Cartan (EC) theory, spacetime carries torsion, which is sourced algebraically by the spin of matter through the
Sciama--Kibble equation~\cite{Hehl1976,Kibble1961,Sciama1962,Shapiro2002,HehlObukhov2007}. Electromagnetism sits uneasily in this
framework. Minimal coupling of $A_\mu$ to the full connection breaks $U(1)$ gauge invariance, so the standard choice is $F=\dd A$,
which decouples the Maxwell field from torsion. Gauge-invariant non-minimal couplings in four dimensions are at least quadratic in
torsion~\cite{ItinHehl2003}, while gauge-breaking minimal couplings have been shown to produce an effective magnetic monopole
density~\cite{Poplawski2011}.

Five dimensions are special. The axial part of the torsion, $\Ax_{\tau\mu\nu}=T_{[\tau\mu\nu]}$, is a 3-form, and so is
$\hodge F$. A coupling linear in both, $T\cdot\hodge F$, is therefore available and gauge invariant. In form language it reads
$e_a\wedge T^a\wedge F$, the Nieh--Yan 3-form~\cite{NiehYan1982,ChandiaZanelli1997} wedged with the field strength. The aim of this
paper is to show that this coupling turns magnetic monopoles, which in 5D are strings, into \emph{torsion defects}. Their charge is
measured by the antisymmetric part of the Riemann--Cartan curvature, and Dirac quantization becomes a quantization of torsion fluxes.
Torsion is the natural geometric description of line defects. In the theory of defects in solids it is the density of
dislocations~\cite{KatanaevVolovich1992}; in Einstein--Cartan gravity torsion line defects describe spinning cosmic strings and cosmic
dislocations~\cite{GaltsovLetelier1993,PuntigamSoleng1997}; and strings in the matter action act as sources of torsion~\cite{Hammond1999}.
Here the defect carries electromagnetic magnetic charge.

Geometric descriptions of electromagnetism through torsion also have a long history. In Kaluza--Klein models with torsion the field
strength can be represented by a component of the 5D torsion 2-form~\cite{Kohler1998}, and in four dimensions the torsion trace has been
proposed as the electromagnetic potential~\cite{Horie1994,Poplawski2009}. A standard objection is that torsion, a spacetime quantity,
cannot carry an internal $U(1)$ symmetry~\cite{BlagojevicHehl2013}. Our construction does not attempt this: $A_\mu$ remains an independent
$U(1)$ gauge field, and the identification of $\hodge F$ with the axial torsion is algebraic and follows from the field equations of a
gauge-invariant action. What is specific to five dimensions is that this identification is linear.

\paragraph{Relation to the Kalb--Ramond model.} In the Einstein--Cartan--Kalb--Ramond (EC--KR) model inspired by string theory, torsion is
identified on shell with the field strength $H=\dd B$ of a 2-form~\cite{KalbRamond1974,MajumdarSenGupta1999,Mukhopadhyaya2004}.
In 5D a 2-form is dual to a vector, and our model is the electromagnetic dual of EC--KR (Sec.~\ref{sec:KR}). Under this duality our
magnetic strings become electric strings of $B$, i.e.\ string sources of torsion. We work throughout in the vector formulation, which
makes the electromagnetic content of each torsion component explicit.

\paragraph{What is known and what is new.} Because the model is dual to EC--KR, and its metric sector is Einstein--Maxwell theory,
several ingredients have counterparts in the literature. Table~\ref{tab:new} separates them from the results of this paper.
\begin{table}[ht]
\centering\small
\renewcommand{\arraystretch}{1.25}
\begin{tabular}{p{7.4cm}p{7.6cm}}
\toprule
\textbf{Known (or obtainable by duality)} & \textbf{New in this paper}\\
\midrule
Torsion fixed on shell by a 3-form field strength, $T\propto H$, in EC--KR~\cite{MajumdarSenGupta1999,Mukhopadhyaya2004}
& The linear, gauge-invariant coupling $T\cdot\hodge F$ in the vector formulation, its Sciama--Kibble solution $T=\alpha\hodge F$, and the
inversion $Z\leftrightarrow1/Z_{\rm KR}$ of the coupling under duality\\
Renormalization of the kinetic term by auxiliary torsion ($Z_{\rm KR}$)
& Maxwell's equations as first-order equations for the axial torsion: electric current $=$ exterior derivative (Nieh--Yan density),
magnetic current $=$ divergence (antisymmetric Riemann--Cartan Ricci)\\
Strings as sources of torsion~\cite{Hammond1999}; torsion line defects~\cite{KatanaevVolovich1992,GaltsovLetelier1993,PuntigamSoleng1997}
& Magnetic monopole strings as torsion defects, with the magnetic sources introduced through the action (Sec.~\ref{sec:dirac-sheet})\\
Dirac quantization for $p$-branes in $D$ dimensions~\cite{Dirac1948,Nepomechie1985,Teitelboim1986}
& Its geometric form as a quantization of the product of torsion fluxes, and its 4D version on the brane\\
Magnetic black string metric of 5D Einstein--Maxwell~\cite{GibbonsMaeda1988,GHS1991}
& The exact torsion of that solution and its curvature source $R_{[tw]}\propto\delta^3$\\
Bulk gauge fields in RS~\cite{Pomarol2000,DHR2000}; gauge theories on an interval~\cite{Csaki2004}; suppression of KR torsion on
the brane~\cite{MSS2002}; non-symmetric extrinsic curvature with torsion~\cite{Acik2019,LuzMena2025}
& Torsion-free induced connection for the photon zero mode; the 4D Maxwell field as the antisymmetric extrinsic curvature of the brane
and the 4D monopole equation as its Gauss law; contact torsion $S^\mu=(\alpha/Z)j^\mu$; 5D--4D map of charges and torsion fluxes\\
\bottomrule
\end{tabular}
\caption{Relation of the results to previous work.}
\label{tab:new}
\end{table}

\paragraph{Choice of the four-dimensional framework.} To connect the 5D objects with 4D physics, a framework for the extra dimension is
needed. Three options were considered.
\begin{itemize}
\item \emph{Space--time--matter (STM).} In the induced-matter theory of Wesson and collaborators, the 5D field equations are those of
vacuum, and 4D matter is induced by the dependence of the metric on the fifth coordinate~\cite{Wesson1999,PonceDeLeon1988,OverduinWesson1997}.
STM is not suited to the present problem, for two reasons. First, in our model the gauge field always gravitates in 5D: neither
$G_{AB}(g)$ nor $G_{AB}(\Gamma)$ vanishes when $F\neq0$ (Sec.~\ref{sec:eqs}). Second, a monopole string is static and independent of
the coordinate along which it extends, so it does not induce matter in the STM sense. One could instead postulate a Riemann--Cartan
vacuum, $R_{AB}(\Gamma)=0$, with $T=\alpha\hodge F$. However, the contracted Bianchi identity then requires
$F_\nu{}^{\rho}\nabla^\mu F_{\mu\rho}=-\frac12\partial_\nu F^2$, which has no static monopole solution: $F^2\propto r^{-4}$
while $F_{r\rho}=0$.
\item \emph{Kaluza--Klein (KK) on $S^1$.} A string wrapped on a circle is a point-like monopole in 4D. For the exact solution of
Sec.~\ref{sec:string} this gives the known dilatonic black hole with coupling $a^2=1/3$~\cite{GibbonsMaeda1988,GHS1991}. The reduction
requires the stabilization of a massless dilaton and of a Wilson-line scalar, and a truncation of the KK vector. We summarize these
results briefly in Appendix~\ref{sec:KKbrief}.
\item \emph{Brane world (RS1).} In a Randall--Sundrum interval~\cite{RS1,RS2}, with the branes as boundaries, the boundary conditions remove the zero modes of $A_5$ and $g_{\mu5}$,
the radion can be stabilized~\cite{GoldbergerWise1999}, and the gauge zero mode is flat~\cite{Pomarol2000,DHR2000}. A magnetic string
stretched across the bulk ends on the branes and appears there as a point-like monopole, as for strings ending on branes in string
theory~\cite{Strominger1996,CallanMaldacena1998}. This is the example we develop (Sec.~\ref{sec:brane}).
\end{itemize}

\paragraph{Summary of results.}
\begin{itemize}
\item The Sciama--Kibble equation is solved uniquely by $T=\alpha\hodge F$, with $\alpha=\kappa\lambda/4c$, where $c$ is the coefficient of
the axial-torsion quadratic form. The effective theory is Einstein--Maxwell with $Z=1+3\kappa\lambda^2/8c$ (Sec.~\ref{sec:model}).
\item $F$ is an algebraic function of the axial torsion, and both electromagnetic sources are derivatives of it:
$\dd\Ax=\frac\alpha Z\mathcal J$ and $\dd\hodge\Ax=-\alpha\mathcal M$. The electric current is the Nieh--Yan density divided by $3\alpha$,
and the magnetic current is the antisymmetric Riemann--Cartan Ricci tensor, so magnetic strings are torsion defects. The couplings undergo
a finite torsion renormalization, and Dirac quantization becomes a quantization of torsion fluxes. The magnetic sources enter the action
through a Dirac sheet, so these statements follow from the action (Sec.~\ref{sec:charges}).
\item An exact magnetic black string dressed with torsion (Sec.~\ref{sec:string}).
\item In RS1:
\begin{itemize}
\item the setting is an interval with constant $\alpha$ (an $S^1/\mathbb Z_2$ orbifold is incompatible with $T=\alpha\hodge F$);
\item the connection induced on the brane is torsion-free for the photon zero mode, and the 4D Maxwell field is the antisymmetric extrinsic curvature of the brane;
\item brane currents induce a contact axial torsion $S^\mu=(\alpha/Z)j^\mu$;
\item the monopole string ends on the branes, and the 4D monopole equation is Gauss's law for the antisymmetric extrinsic curvature;
\item the monopole mass is finite and UV-dominated;
\item the Dirac integer is the same for the 5D bare, 5D canonical and 4D effective charges: the torsion renormalization and the
dilution over the interval act oppositely on electric and magnetic charges, and the torsion-flux quantization carries over to the brane;
\item the contact torsion lies more than twenty orders of magnitude below current bounds.
\end{itemize}
(Sec.~\ref{sec:brane}).
\end{itemize}
All identities were checked numerically on generic configurations (Appendix~\ref{app:numerics}).

\section{Conventions}\label{sec:conv}
We use signature $(-,+,+,+,+)$, $\hbar=c_{\rm light}=1$, a metric-compatible connection with
$\nabla_\mu V^\tau=\partial_\mu V^\tau+\Gamma^\tau{}_{\mu\nu}V^\nu$, and torsion
$T^\tau{}_{\mu\nu}=\Gamma^\tau{}_{\mu\nu}-\Gamma^\tau{}_{\nu\mu}$. The contortion
$K_{\tau\mu\nu}=\frac12(T_{\tau\mu\nu}+T_{\mu\tau\nu}+T_{\nu\tau\mu})$ satisfies
$\Gamma=\{\}+K$ and $K^\tau{}_{\tau\nu}=-T_\nu$, with $T_\mu\equiv T^\tau{}_{\mu\tau}$. The torsion decomposes into
irreducible parts as $T_{\tau\mu\nu}=\frac14(g_{\tau\nu}T_\mu-g_{\tau\mu}T_\nu)+\Ax_{\tau\mu\nu}+t_{\tau\mu\nu}$
($5+10+35$ components). Curvature conventions are
$R^\rho{}_{\sigma\mu\nu}=\partial_\mu\Gamma^\rho{}_{\nu\sigma}-\partial_\nu\Gamma^\rho{}_{\mu\sigma}
+\Gamma^\rho{}_{\mu\tau}\Gamma^\tau{}_{\nu\sigma}-\Gamma^\rho{}_{\nu\tau}\Gamma^\tau{}_{\mu\sigma}$ and
$R_{\sigma\nu}=R^\rho{}_{\sigma\rho\nu}$. Then
\begin{equation}\label{eq:Rdec}
R(\Gamma)=R(g)+\tfrac14T_{\tau\mu\nu}T^{\tau\mu\nu}+\tfrac12T_{\tau\mu\nu}T^{\nu\mu\tau}-T_\mu T^\mu+2\nabla_\mu T^\mu ,
\end{equation}
which equals $R(g)-\frac14\Ax^2$ for purely axial torsion. For axial torsion (constant or not),
\begin{equation}\label{eq:RicGamma}
R_{\mu\nu}(\Gamma)=R_{\mu\nu}(g)-\tfrac14\Ax_{\mu\rho\sigma}\Ax_\nu{}^{\rho\sigma}+\tfrac12\nabla^\tau\Ax_{\tau\nu\mu}.
\end{equation}
The Levi-Civita tensor is $\varepsilon_{01234}=+\sqrt{-g}$, and
$(\hodge\omega)_{\mu_1\ldots\mu_{5-p}}=\frac1{p!}\varepsilon_{\mu_1\ldots\mu_{5-p}\nu_1\ldots\nu_p}\omega^{\nu_1\ldots\nu_p}$.
In 5D Lorentzian signature $\hodge\hodge=-1$ on all forms, and
\begin{equation}\label{eq:starF}
(\hodge F)^2=-3F_{\mu\nu}F^{\mu\nu},\qquad
(\hodge F)_{\mu\rho\sigma}(\hodge F)_\nu{}^{\rho\sigma}=2F_{\mu\rho}F_\nu{}^\rho-g_{\mu\nu}F^2 .
\end{equation}
In forms, $T^a=\frac12T^a{}_{\mu\nu}\dd x^\mu\wedge\dd x^\nu$ and $e_a\wedge T^a=3\Ax_{(3)}$. The Nieh--Yan identity reads
\begin{equation}\label{eq:NY}
\dd(e_a\wedge T^a)=T^a\wedge T_a-R_{ab}\wedge e^a\wedge e^b\equiv\NY .
\end{equation}

\section{The model}\label{sec:model}
\subsection{Action and Sciama--Kibble equation}
We consider
\begin{equation}\label{eq:action}
S=\int\dd^5x\,e\left[\frac{1}{2\kappa}\Big(R(\Gamma)+\beta\,\Ax_{\tau\mu\nu}\Ax^{\tau\mu\nu}\Big)
-\frac14F_{\mu\nu}F^{\mu\nu}+\frac\lambda4\,T_{\tau\mu\nu}(\hodge F)^{\tau\mu\nu}+A_\mu J^\mu\right],
\qquad F=\dd A ,
\end{equation}
where $\beta$ allows for the most general quadratic term in the only torsion component that couples to $\hodge F$.
The interaction is manifestly gauge invariant and only sees the axial part of the torsion. In forms,
\begin{equation}\label{eq:forms}
\frac\lambda4T\cdot\hodge F\;\mathrm{vol}=-\frac{3\lambda}{2}\Ax_{(3)}\wedge F=-\frac\lambda2\,e_a\wedge T^a\wedge F
\;\simeq\;-\frac\lambda2\,\NY\wedge A ,
\end{equation}
where the last form holds up to a boundary term (see Sec.~\ref{sec:brane} for the case with boundaries). We define the axial coefficient $c\equiv\frac14-\beta$ and require $c>0$. The pure EC
case is $c=1/4$.

Varying with respect to $T_{\tau\mu\nu}$ gives the modified Sciama--Kibble equation. It is algebraic, and its operator is invertible
on all three irreducible parts. The trace and tensor parts vanish, and
\begin{equation}\label{eq:torsion}
-\frac{c}{\kappa}\,\Ax+\frac\lambda4\hodge F=0\quad\Longrightarrow\quad
\boxed{\;T_{\tau\mu\nu}=\alpha\,(\hodge F)_{\tau\mu\nu},\qquad \alpha\equiv\frac{\kappa\lambda}{4c}\;}
\end{equation}
The source of the torsion is the dual field strength $\hodge F$. In standard EC theory this place is occupied by the spin tensor of matter; here no spin is involved, and the torsion is fixed by the gauge field alone. Torsion does not propagate and vanishes
wherever $F=0$.

\subsection{Effective theory}
Since torsion is auxiliary, substituting~\eqref{eq:torsion} back into~\eqref{eq:action} is legitimate. Using~\eqref{eq:starF},
\begin{equation}\label{eq:Z}
S_{\rm eff}=\int e\left[\frac{R(g)}{2\kappa}-\frac Z4F_{\mu\nu}F^{\mu\nu}+A_\mu J^\mu\right],\qquad
Z=1+\frac{3\kappa\lambda^2}{8c}.
\end{equation}
For field configurations, the model is thus Einstein--Maxwell theory with a coupling renormalized by torsion. Its content lies in
the identification of each electromagnetic quantity with a geometric one, which we develop in Sec.~\ref{sec:charges}.

\section{Field equations}\label{sec:eqs}
\paragraph{Maxwell.} Varying $A_\mu$, and using
$\frac\lambda4T\cdot\hodge F=\frac{3\lambda}{4}(\hodge\Ax)^{\mu\nu}F_{\mu\nu}$,
\begin{equation}\label{eq:maxwell}
\nabla_\mu H^{\mu\nu}=-J^\nu,\qquad H^{\mu\nu}=F^{\mu\nu}-\tfrac{3\lambda}{2}(\hodge\Ax)^{\mu\nu},\qquad \dd F=0 .
\end{equation}
Axial torsion acts as a polarization--magnetization tensor of the vacuum. On shell $\hodge\Ax=-\alpha F$, so
$H=ZF$: this is a Lorentz-covariant constitutive relation with $\varepsilon_r=1/\mu_r=Z$, which leaves the light cone unchanged.
In forms, $\hodge H=\hodge F+\frac\lambda2e_a\wedge T^a$, so that
\begin{equation}\label{eq:maxwellforms}
\dd\hodge F+\frac\lambda2\,\NY=\mathcal J ,
\end{equation}
where $\mathcal J$ is the current 4-form. Current conservation, $\dd\mathcal J=0$, holds identically because $\NY$ is exact.

\paragraph{Einstein.} From~\eqref{eq:Z}, $G_{\mu\nu}(g)=\kappa Z\,\Theta^{\rm Max}_{\mu\nu}$, with
$\Theta^{\rm Max}_{\mu\nu}=F_{\mu\rho}F_\nu{}^\rho-\frac14g_{\mu\nu}F^2$. The Einstein tensor of the full connection follows
from~\eqref{eq:RicGamma} and~\eqref{eq:starF}. Its antisymmetric part is $\propto\hodge\dd F=0$, and
\begin{equation}\label{eq:GGamma}
G_{\mu\nu}(\Gamma)=\kappa Z\,\Theta^{\rm Max}_{\mu\nu}-\frac{\alpha^2}{2}\Big(F_{\mu\rho}F_\nu{}^\rho+\tfrac14g_{\mu\nu}F^2\Big),
\qquad R(\Gamma)=R(g)+\tfrac34\alpha^2F^2 .
\end{equation}
Neither $G(g)$ nor $G(\Gamma)$ vanishes in the presence of $F$: the gauge field always gravitates in 5D.

\section{Charges, monopole strings and quantization}\label{sec:charges}
\subsection{Maxwell's equations written in terms of torsion}\label{sec:FofT}
The Sciama--Kibble solution~\eqref{eq:torsion} can be inverted. Since $\hodge\hodge=-1$, the field strength is an algebraic
function of the axial torsion,
\begin{equation}\label{eq:FofT}
\boxed{\;F=-\frac1\alpha\,\hodge\Ax_{(3)},\qquad
F_{\mu\nu}=-\frac{1}{6\alpha}\,\varepsilon_{\mu\nu\rho\sigma\gamma}\,\Ax^{\rho\sigma\gamma},\qquad
\hodge F=\frac1\alpha\,\Ax_{(3)}\;}
\end{equation}
We now let both kinds of sources be present: an electric current 4-form $\mathcal J$ and a magnetic current 3-form $\mathcal M$,
\begin{equation}
Z\,\dd\hodge F=\mathcal J,\qquad \dd F=\mathcal M .
\end{equation}
Substituting~\eqref{eq:FofT}, Maxwell's equations become first-order equations for the torsion alone:
\begin{equation}\label{eq:MaxwellT}
\boxed{\;\dd\Ax_{(3)}=\frac{\alpha}{Z}\,\mathcal J,\qquad \dd\hodge\Ax_{(3)}=-\alpha\,\mathcal M\;}
\end{equation}
In components,
\begin{gather}
J^\nu=-\nabla_\mu\big(ZF^{\mu\nu}\big)=-\frac{Z}{6\alpha}\,\varepsilon^{\nu\mu\rho\sigma\gamma}\,\partial_\mu\Ax_{\rho\sigma\gamma}
\qquad(\text{curl of the torsion}),\label{eq:JofT}\\
(\hodge\dd F)_{\mu\nu}=\frac1\alpha\,\nabla^\tau\Ax_{\tau\mu\nu}
\qquad(\text{divergence of the torsion}).\label{eq:KofT}
\end{gather}
Both kinds of electromagnetic source are therefore derivatives of one geometric object, the axial torsion. Electric charge
measures its \emph{exterior derivative} (curl), and magnetic charge measures its \emph{codifferential} (divergence). Away from all
sources the axial torsion is a harmonic 3-form, $\dd\Ax=\dd\hodge\Ax=0$. Maxwell's equations are thus the statement of how
the torsion fails to be harmonic.

If the torsion, rather than $A$, is regarded as the fundamental variable, a magnetic source is simply a torsion with non-zero
divergence, and no Dirac string is needed at the level of the field equations~\eqref{eq:MaxwellT}. The potential $A$, and with it
the Dirac string, enters only through the coupling $q\int A$ of charged matter; this is where charge quantization originates
(Sec.~\ref{sec:dirac}). Section~\ref{sec:dirac-sheet} shows how the magnetic sources enter the action, and the following subsections
express~\eqref{eq:MaxwellT} in terms of curvature.

\subsection{Electric current as Nieh--Yan density}
Since $e_a\wedge T^a=3\Ax_{(3)}$, the Nieh--Yan identity~\eqref{eq:NY} states $\NY=3\,\dd\Ax_{(3)}$, so the electric equation
in~\eqref{eq:MaxwellT} is a statement about the Nieh--Yan density. Explicitly, with $\hodge F=\frac1{3\alpha}e_a\wedge T^a$,
\begin{equation}\label{eq:gaussNY}
\dd\hodge F=\frac{1}{3\alpha}\,\NY=\frac{1}{3\alpha}\big(T^a\wedge T_a-R_{ab}\wedge e^a\wedge e^b\big).
\end{equation}
Combined with $Z\,\dd\hodge F=\mathcal J$, this gives $\NY=\frac{3\alpha}{Z}\mathcal J$: electric charges are sources of Nieh--Yan density.
The term $R_{ab}\wedge e^a\wedge e^b\propto R_{[\mu\nu\rho\sigma]}(\Gamma)$ measures the failure of the cyclic Bianchi identity,
$R^a{}_b\wedge e^b=DT^a$. By Stokes' theorem,
\begin{equation}
Q_e\equiv\int_{\Sigma_4}\mathcal J=Z\oint_{S^3}\hodge F=\frac{Z}{3\alpha}\oint_{S^3}e_a\wedge T^a ,
\end{equation}
so the electric charge is a flux of axial torsion through a 3-sphere.

\subsection{Magnetic strings in the action}\label{sec:dirac-sheet}
The action~\eqref{eq:action} uses $F=\dd A$, which implies $\dd F=0$. Magnetic sources are included as in Dirac's theory of
monopoles~\cite{Dirac1948}, extended to extended objects in $D$ dimensions~\cite{Nepomechie1985,Teitelboim1986}. Let $W$ be the worldsheet
of a magnetic string with charge $g$, and $\Sigma$ a three-dimensional Dirac sheet with $\partial\Sigma=W$. Denote by $\delta_W$ and
$\delta_\Sigma$ the Poincaré-dual distributions (a 3-form and a 2-form), so that $\dd\delta_\Sigma=\delta_W$ up to an orientation sign.
In every term of~\eqref{eq:action} we replace
\begin{equation}\label{eq:diracsheet}
F=\dd A+g\,\delta_\Sigma ,\qquad\text{so that}\qquad \dd F=g\,\delta_W\equiv\mathcal M ,
\end{equation}
and we add the Nambu--Goto action $-\mathcal T_0\int_W\dd^2\sigma\sqrt{-\gamma}$ of the string. Then:
\begin{itemize}
\item The variation with respect to $T$ is still algebraic. It gives $T=\alpha\hodge F$ with the full $F$ of~\eqref{eq:diracsheet}, which is
regular away from $W$: the singular part of $\dd A$ on $\Sigma$ cancels $g\delta_\Sigma$.
\item The variation with respect to $A$ gives $\nabla_\mu H^{\mu\nu}=-J^\nu$ with $H=ZF$, as before. Together with~\eqref{eq:diracsheet},
these are Maxwell's equations with both sources, and~\eqref{eq:MaxwellT} follows from the action.
\item Moving the Dirac sheet, $\Sigma\to\Sigma'$, changes $g\delta_\Sigma$ by an exact form and by $g\,\delta_V$, with $V$ a 4-volume such that
$\partial V=\Sigma'-\Sigma$. The coupling $q\int A$ of an electric charge whose worldline crosses $V$ changes by $\pm qg$. The sheet is
unobservable only if $qg\in2\pi\mathbb Z$, which is the condition~\eqref{eq:dirac} below.
\item The variation with respect to the embedding of $W$ gives the equation of motion of the string, including the magnetic Lorentz
force. We do not need it here.
\end{itemize}
The statements of the next subsection, in particular that the magnetic current is the antisymmetric Ricci tensor, therefore follow
from the action and are not an interpretation of a field introduced by hand.

\subsection{Monopole strings as antisymmetric Ricci curvature}
The magnetic dual of a point particle in $D$ dimensions is a $(D-4)$-brane, so in 5D magnetic sources are strings, with flux
$\oint_{S^2}F$ through a 2-sphere linking the string. If $\dd F\neq0$, for instance at the core of a string or when $A$ is defined
only locally, the divergence~\eqref{eq:KofT} of the torsion is non-zero. By~\eqref{eq:RicGamma} that divergence is the
antisymmetric part of the Riemann--Cartan Ricci tensor, $R_{[\mu\nu]}(\Gamma)=-\frac12\nabla^\tau\Ax_{\tau\mu\nu}$, so
\begin{equation}\label{eq:monopole}
\boxed{\;R_{[\mu\nu]}(\Gamma)=-\frac\alpha2\,(\hodge\dd F)_{\mu\nu}\;}
\end{equation}
The magnetic string current, the 2-form $\hodge\dd F$ tangent to the worldsheet, is the antisymmetric part of the Riemann--Cartan
Ricci tensor. Equivalently, $Q_m=\oint_{S^2}F=-\alpha^{-1}\oint_{S^2}\hodge\Ax_{(3)}$. A magnetic string is therefore a
\emph{torsion defect}: a line (worldsheet) on which the cyclic symmetry of the Riemann--Cartan Ricci tensor is broken.

\subsection{Finite renormalization of the couplings}\label{sec:renorm}
Torsion renormalizes the Maxwell coupling by the constant factor $Z$. With the canonically normalized field $F_c=\sqrt Z F$, the
canonical electric charge is $q_c=q/\sqrt Z<q$, and a point charge has $\oint_{S^3}\hodge F=q/Z$: the torsion-polarized vacuum reduces the
electric flux, and the polarization density is the Nieh--Yan density $\NY=3\alpha\mathcal J/Z$. The magnetic flux $\oint F$ is fixed by
$\dd F=0$, so in canonical units $g_c=\sqrt Z\,g$: magnetic charge is enhanced. Both effects are finite and independent of scale; they
are not a running of the coupling.

\subsection{Dirac quantization and torsion-flux quantization}\label{sec:dirac}
Since the model admits magnetic strings (Sec.~\ref{sec:string}), Dirac's argument~\cite{Dirac1931} applies. The Aharonov--Bohm phase
is $e^{iq\oint A}$, with the \emph{bare} charge, and requiring the Dirac string to be unobservable gives
\begin{equation}\label{eq:dirac}
q\oint_{S^2}F=2\pi n,\qquad n\in\mathbb Z .
\end{equation}
In 5D, $[q]=M^{-1/2}$ and $[\oint F]=M^{1/2}$. This condition is invariant under torsion renormalization, $q_{\rm ef}\,g_c=qg$.
Using the dictionaries above, $\oint_{S^3}e_a\wedge T^a=3\alpha q/Z$ and $\oint_{S^2}\hodge\Ax_{(3)}=-2\pi n\alpha/q$, so
\begin{equation}\label{eq:fluxquant}
\boxed{\;\Big(\oint_{S^3}e_a\wedge T^a\Big)\Big(\oint_{S^2}\hodge\Ax_{(3)}\Big)=-6\pi n\,\frac{\alpha^2}{Z}
=-\frac{6\pi n\,\kappa^2\lambda^2}{2c\,(8c+3\kappa\lambda^2)}\;}
\end{equation}
The product of electric and magnetic torsion fluxes is quantized in a unit that does not depend on the charges. It increases with
$\lambda$ and saturates at $\pi\kappa/c$ ($=4\pi\kappa$ for pure EC): at strong coupling the torsion-flux quantum is set by the 5D
gravitational coupling. The overall sign depends on orientation conventions. The corresponding statements for charges on a brane, and
the relation between 5D and 4D charges, are given in Sec.~\ref{sec:charges4D}.

\subsection{Remark: the dual Kalb--Ramond formulation}\label{sec:KR}
Consider the EC--KR model~\cite{MajumdarSenGupta1999,Mukhopadhyaya2004} with Lagrangian
$\frac1{2\kappa}R(\Gamma)-\frac1{12}H^2+\frac{\tilde\lambda}4T\cdot H$. Treat $H$ as an independent 3-form, impose $\dd H=0$ with a
multiplier 1-form $A$, and eliminate $H$ (it is algebraic: $H=\frac{3\tilde\lambda}{2}\Ax+\hodge F$). The result is~\eqref{eq:action} with
$\lambda=\tilde\lambda$ and $\beta=\frac38\kappa\tilde\lambda^2$, and the couplings are inverted, $Z=1/Z_{\rm KR}$ with
$Z_{\rm KR}=1-\frac32\kappa\tilde\lambda^2$. The two formulations
are classically equivalent, and the duality exchanges sources. Our point-like electric charges (flux through $S^3$) are magnetic
sources of $B$. Our magnetic strings (flux through $S^2$) are electric strings of $B$, i.e.\ strings that source $H$ and hence torsion,
in line with Ref.~\cite{Hammond1999}. We use the vector formulation, in which these strings carry
electromagnetic magnetic charge.

\section{Exact magnetic black string dressed with torsion}\label{sec:string}
Let $w$ be the coordinate along the string and $f_\pm=1-r_\pm/r$. The configuration
\begin{equation}\label{eq:string}
\boxed{\;\dd S^2=-f_+\dd t^2+f_-\dd w^2+\frac{\dd r^2}{f_+f_-}+r^2\dd\Omega^2,\qquad
F=Q\sin\theta\,\dd\theta\wedge\dd\phi,\qquad \kappa ZQ^2=\tfrac32r_+r_-\;}
\end{equation}
solves the field equations of Sec.~\ref{sec:eqs} exactly. The metric is the magnetically charged black string of 5D Einstein--Maxwell
theory~\cite{GibbonsMaeda1988,GHS1991,Shoom2009}. The new element is the torsion that accompanies it. The worldsheet is the $(t,w)$
plane, the event horizon is at $r=r_+$ for $r_+>r_-$, and the extremal case $r_+=r_-$ is boost invariant in $(t,w)$. Since
$\sqrt{-g}=r^2\sin\theta$, the torsion is \emph{exactly}
\begin{equation}
T_{trw}=\frac{\alpha Q}{r^2},\qquad
\Gamma^w{}_{[tr]}=\frac{\alpha Q}{2r^2f_-},\quad \Gamma^t{}_{[rw]}=-\frac{\alpha Q}{2r^2f_+},\quad \Gamma^r{}_{[wt]}=\frac{\alpha Q\,f_+f_-}{2r^2}.
\end{equation}
It is a hedgehog on the worldsheet ($T_{t\,i\,w}=\alpha B_i$ in Cartesian coordinates), regular at the horizon. Outside the core,
$\dd F=0$, $\nabla_AF^{AB}=0$ and $\NY=0$. The magnetic charge sits in $R_{[tw]}(\Gamma)=2\pi\alpha Q\,\delta^3(\vec x)$, with
$\int\dd^3x\,R_{[tw]}=\frac\alpha2\oint F$, by~\eqref{eq:monopole}. Here the orientation is $\varepsilon_{t123w}=+\sqrt{-g}$, with
Cartesian coordinates $x^i$ transverse to the string, for which $(\hodge\dd F)_{tw}=-\nabla\cdot\mathbf B=-4\pi Q\,\delta^3(\vec x)$.
Solving $G_{\mu\nu}(g)=\kappa Z\,\Theta^{\rm Max}_{\mu\nu}$ to first order gives the general linearized static solution, which contains
the string tension $m$ and the magnetic energy $k_Q=\kappa ZQ^2/3$ as independent parameters (checked numerically, Appendix~\ref{app:numerics}).
For example, $g_{tt}=-g_{ww}=-(1-2m/r+k_Q/r^2)$ and
$g_{rr}=1+4m/r-5k_Q/2r^2$ describe a horizonless, boost-invariant monopole string. The black string~\eqref{eq:string} lies in the
regime $k_Q=O(m^2)$. Black strings are subject to the Gregory--Laflamme instability~\cite{GregoryLaflamme1993}, which for magnetically
charged strings is weakened by the charge~\cite{Shoom2009}.

\section{Four-dimensional realization in a brane world}\label{sec:brane}
\subsection{Set-up: RS1 on an interval}
We take the RS1 warped geometry~\cite{RS1} on the interval $0\le y\le\pi R$,
\begin{equation}
\dd S^2=e^{-2ky}\eta_{\mu\nu}\dd x^\mu\dd x^\nu+\dd y^2 ,
\end{equation}
with the UV brane at $y=0$ and the IR brane at $y=\pi R$ as the two boundaries of spacetime, and the radion stabilized~\cite{GoldbergerWise1999}.
The coupling constant $\lambda$, and therefore $\alpha$, are constants: $T=\alpha\hodge F$ holds throughout the bulk and up to the branes, exactly
as it follows from the action. We do not identify $y$ with $-y$. An $S^1/\mathbb Z_2$ orbifold would be inconsistent with this: the reflection
$y\to-y$ reverses the orientation, so a $\mathbb Z_2$-symmetric configuration has $\hodge F\to-\hodge F$ while the torsion, being part of a
$\mathbb Z_2$-even connection, is invariant. The relation $T=\alpha\hodge F$ with constant $\alpha$ then forces $T=\hodge F=0$. On the interval
the bulk term $\frac\lambda4T\cdot\hodge F$ need not be invariant under any reflection, and no such restriction arises. (Assigning
odd parity to $A_\mu$ instead would remove the photon zero mode.)

The boundary conditions follow from the variational principle on a manifold with boundary~\cite{Csaki2004}. For the gauge field, the
boundary term of the variation, together with a brane-localized current $j^\mu$ coupled as $\int\dd^4x\sqrt{-h}\,j^\mu A_\mu$, gives at
the UV brane
\begin{equation}\label{eq:bcA}
\sqrt{-g}\,H^{y\mu}+\sqrt{-h}\,j^\mu=0\quad\Longrightarrow\quad E^\mu\equiv h^{\mu\nu}F_{\nu y}=\frac{j^\mu}{Z}\qquad(y=0),
\end{equation}
using $H=ZF$ on shell. At the IR brane, whose outward normal is $+\partial_y$, the sign is reversed: $E^\mu=-j^\mu_{\rm IR}/Z$. Away from brane currents $F_{\mu y}=0$: $A_\mu$ obeys Neumann conditions, and
$A_y$ can be set to zero. The gauge zero mode $A_\mu(x)$ is therefore flat in $y$, and the 4D coupling of a charge $q$ is~\cite{Pomarol2000,DHR2000}
\begin{equation}
e_4=\frac{q}{\sqrt{Z\,\pi R}} .
\end{equation}
The Wilson-line scalar and the KK vector, which were problematic on $S^1$, have no zero modes. With Neumann conditions for $A_\mu$ at
both ends the gauge parameter is unrestricted on the boundaries, so $\int_0^{\pi R}A_y\,\dd y$ is pure gauge~\cite{Csaki2004}, and
$g_{\mu y}$ has no zero mode on the interval~\cite{RS1}. The axial torsion adds no boundary terms
to the variation of $R(\Gamma)$, because the traces $g^{\mu\nu}\delta K^\tau{}_{\mu\nu}$ and $\delta K^\mu{}_{\mu\nu}$ vanish for it.
No extra boundary conditions on torsion arise, consistent with its algebraic character.

On a spacetime with boundaries, the two forms of the coupling in~\eqref{eq:forms} are not equivalent. Since
$\dd(e_a\wedge T^a\wedge A)=\NY\wedge A-e_a\wedge T^a\wedge\dd A$,
\begin{equation}
-\frac\lambda2\int_Me_a\wedge T^a\wedge F=-\frac\lambda2\int_M\NY\wedge A+\frac\lambda2\int_{\partial M}e_a\wedge T^a\wedge A .
\end{equation}
Under $A\to A+\dd\chi$ the boundary term changes by $\mp\frac\lambda2\int_{\partial M}\chi\,\NY$, which does not vanish unless the Nieh--Yan
density pulled back to the branes does. The theory on the interval is therefore defined by the component form in~\eqref{eq:action},
which is manifestly gauge invariant. The form $\NY\wedge A$ is used only as a bulk identity.

\subsection{The monopole string stretched across the bulk}
Consider a string along $y$ at $\vec x=0$, spanning the whole interval, with $F=Q\sin\theta\,\dd\theta\wedge\dd\phi$ in spherical coordinates
$(t,r,\theta,\phi,y)$. In the probe approximation (no backreaction on the RS background) this is an exact solution. Since
$\sqrt{-g}F^{\theta\phi}=Q/r^2$ is independent of $y$, one has $\nabla_AF^{AB}=0$, and $\dd F=0$ away from $r=0$. It satisfies the
boundary conditions~\eqref{eq:bcA} with $j=0$, because $F_{\mu y}=0$. The flux $\oint_{S^2}F=4\pi Q$ is the same on every slice.

The string \emph{ends} on both branes. This is allowed because the boundary conditions are of Neumann type: the boundary value of $A_\mu$
is a 4D gauge field on each brane, and the endpoint of the string is a magnetic monopole of that field, with $\dd F_4=4\pi Q\,\delta^3(\vec x)$.
This is the same mechanism by which strings end on D-branes~\cite{Strominger1996,CallanMaldacena1998}. With Dirichlet conditions
($A_\mu|_{\rm brane}=0$) the tangential field would vanish on the brane, and the string could not end there. Measured in the coordinates
$x^\mu$, both branes carry charge $Q$; relative to the outward normals of the two boundaries the orientations are opposite. In the
4D zero-mode theory there is a single monopole of charge $Q$.

\begin{figure}[t]
\centering
\begin{tikzpicture}[scale=0.95,>=stealth]
\shade[left color=blue!14,right color=blue!2] (0,-2.4) rectangle (9,2);
\draw[domain=0:9,smooth,gray,thick,dashed] plot (\x,{1.05+0.8*exp(-0.35*\x)});
\node[gray,anchor=south] at (6.8,1.15) {\footnotesize warp factor $e^{-2ky}$};
\draw[line width=1.6pt] (0,-2.6) -- (0,2.2);
\draw[line width=1.6pt] (9,-2.6) -- (9,2.2);
\node[above] at (0,2.2) {\small UV brane, $y=0$};
\node[above] at (9,2.2) {\small IR brane, $y=\pi R$};
\draw[line width=2.2pt,red!70!black] (0,0) -- (9,0);
\foreach \x in {2.2,4.5,6.8} {\draw[blue!60!black,thick] (\x,0) ellipse (0.22 and 0.62);}
\node[red!70!black,anchor=south,fill=white,fill opacity=0.7,text opacity=1,inner sep=1pt] at (4.5,0.68) {\footnotesize magnetic string: $\oint_{S^2}F=4\pi Q$ on every slice};
\node[blue!60!black,below] at (4.5,-0.65) {\footnotesize $T_{\hat t\hat r\hat y}=\alpha Q/r_{\rm phys}^2$ (same on every slice)};
\foreach \b in {0,9} {
  \fill[red!70!black] (\b,0) circle (0.11);
  \draw[->,thick,red!70!black] (\b,0.18) -- (\b,1.0);
  \draw[->,thick,red!70!black] (\b,-0.18) -- (\b,-1.0);
}
\node[align=center,below] at (0,-2.65) {\small $\Gamma^{(4)}=\Gamma[h]$\\ \small $\mathcal K_{[\mu\nu]}=\frac\alpha2\hodge_4F$\\ \small $\nabla\cdot\mathbf B=4\pi Q\,\delta^3$};
\node[align=center,below] at (9,-2.65) {\small $\Gamma^{(4)}=\Gamma[h]$\\ \small $\mathcal K_{[\mu\nu]}=\frac\alpha2\hodge_4F$\\ \small $\nabla\cdot\mathbf B=4\pi Q\,\delta^3$};
\node[align=center] at (4.5,-1.85) {\footnotesize bulk: $T=\alpha\hodge F$;\ \ $R_{[\mu\nu]}(\Gamma)=-\frac\alpha2(\hodge\dd F)_{\mu\nu}$\\ \footnotesize is non-zero only on the string};
\end{tikzpicture}
\caption{The monopole string in RS1 on an interval (schematic). The string (red) stretches along $y$ and ends on both branes, where its
endpoints are point-like monopoles of the boundary gauge field (red arrows: radial magnetic field within the brane). The flux through the
2-spheres linking the string (blue) and the orthonormal torsion are the same on every slice. On the branes the induced connection is
torsion-free, and the torsion appears as the antisymmetric extrinsic curvature $\mathcal K_{[\mu\nu]}=\frac\alpha2\hodge_4F$, whose divergence
is the 4D magnetic charge. The dashed curve is the warp factor.}
\label{fig:string}
\end{figure}
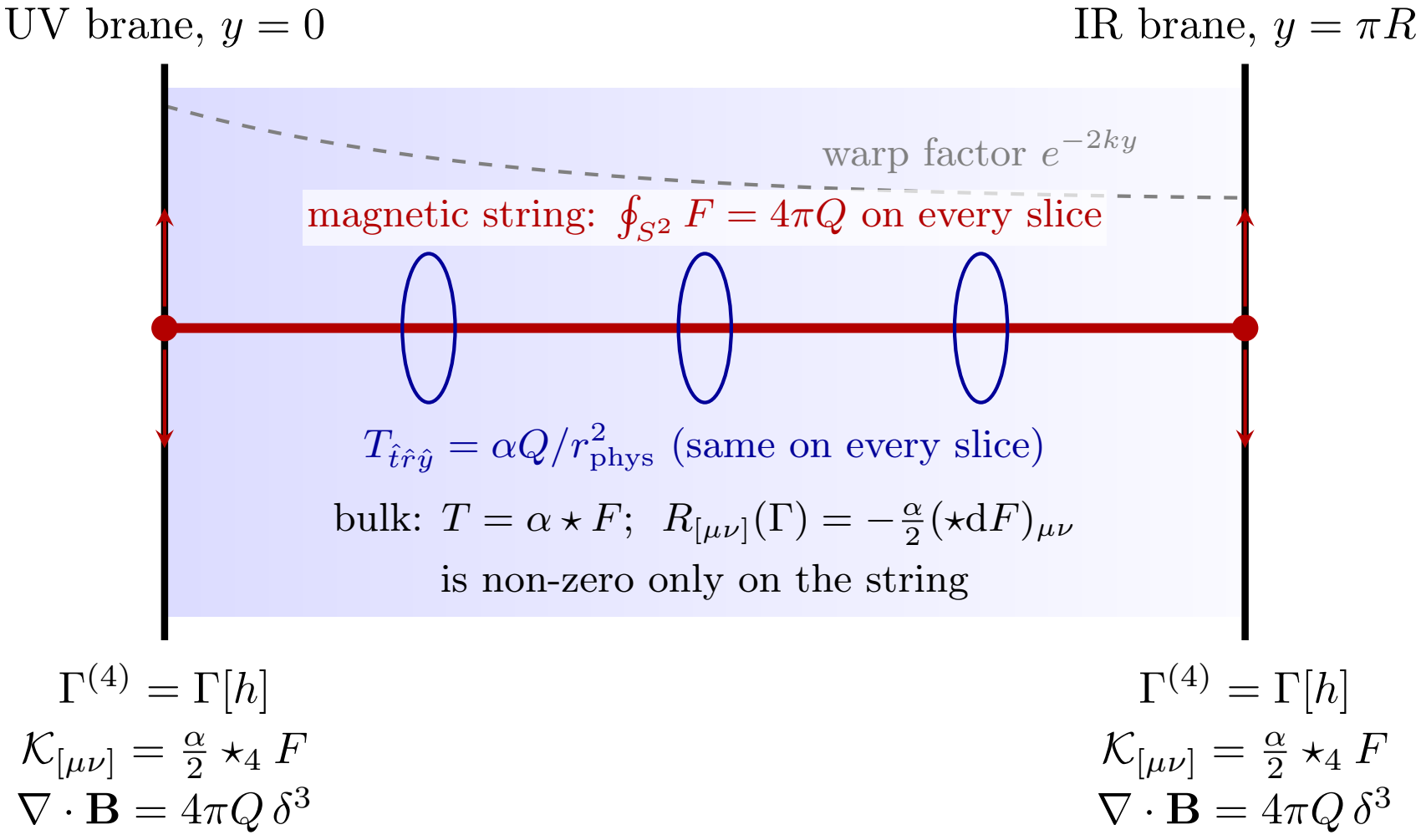

The configuration is shown in Fig.~\ref{fig:string}. The torsion is
\begin{equation}
T_{try}=\frac{\alpha Q}{r^2},\qquad T^y{}_{tr}=\frac{\alpha Q}{r^2},\qquad T_{\hat t\hat r\hat y}=\frac{\alpha Q}{r_{\rm phys}^2},
\end{equation}
where $r_{\rm phys}=e^{-ky}r$ is the proper distance on the slice. The torsion seen by a local observer is the same on every slice. It is a
Coulomb-like field in the direction transverse to the brane, dual to the monopole's magnetic field.

\subsection{Induced connection and the brane as a torsion boundary}\label{sec:induced}
\paragraph{Gauss decomposition with torsion.} Let $n=\partial_y$ be the unit normal to the slices $y=\text{const}$ and $h_{\mu\nu}=e^{-2ky}\eta_{\mu\nu}$
the induced metric. With the convention $\nabla_XY=\Gamma^A{}_{XY}\partial_A$, the 5D connection splits into a tangential and a normal part,
\begin{equation}
\nabla_\sigma\partial_\gamma=\Gamma^{(4)\rho}{}_{\sigma\gamma}\,\partial_\rho+\mathcal K_{\sigma\gamma}\,n ,
\end{equation}
and both pieces receive a contribution from the torsion $T=\alpha\hodge F$. We split the axial torsion as
$\Ax_{(3)}=\Ax^{(4)}+\dd y\wedge N$, with $N_{\mu\nu}\equiv\Ax_{y\mu\nu}$.
\begin{itemize}
\item \emph{Induced connection.} It is metric compatible with respect to $h$, and
\begin{equation}\label{eq:indconn}
\Gamma^{(4)\rho}{}_{\sigma\gamma}=\Gamma^\rho{}_{\sigma\gamma}[h]+\tfrac12\Ax^{(4)\rho}{}_{\sigma\gamma},\qquad
\Ax^{(4)}_{\rho\sigma\gamma}=\alpha\,\varepsilon^{(4)}_{\rho\sigma\gamma\delta}E^\delta,\qquad E_\delta\equiv F_{\delta y}.
\end{equation}
Equivalently, the 4D axial torsion vector is $S^\mu\equiv\frac16\varepsilon_{(4)}^{\mu\rho\sigma\gamma}\Ax^{(4)}_{\rho\sigma\gamma}=\alpha E^\mu$.
For the gauge zero mode $E=0$, so $\Ax^{(4)}=0$: \emph{the connection induced on the brane is the Levi-Civita connection of $h$}.
\item \emph{Generalized extrinsic curvature.} $\mathcal K_{\sigma\gamma}\equiv\Gamma_{y\sigma\gamma}$ is no longer symmetric:
\begin{equation}\label{eq:Kext}
\mathcal K_{\sigma\gamma}=-\tfrac12\partial_yh_{\sigma\gamma}+\tfrac12N_{\sigma\gamma},\qquad
\mathcal K_{(\sigma\gamma)}=k\,h_{\sigma\gamma},\qquad
\mathcal K_{[\sigma\gamma]}=\frac{\alpha}{2}\,(\hodge_4F)_{\sigma\gamma}.
\end{equation}
The symmetric part is the usual one of the RS slicing; its value at the boundaries is fixed by the brane tensions~\cite{RS1}, and torsion does
not modify it, since $R_{(\mu\nu)}(\Gamma)-R_{(\mu\nu)}(g)=-\frac14\Ax_{\mu\rho\sigma}\Ax_\nu{}^{\rho\sigma}$ is smooth. The antisymmetric part is
new, and it is non-zero \emph{on} the branes. The Weingarten relation holds in the form $\Gamma_{\rho\sigma y}=-\mathcal K_{\sigma\rho}$.
That torsion makes the extrinsic curvature, or equivalently the Weingarten map, non-symmetric is a general property of hypersurfaces
in Riemann--Cartan spaces~\cite{Acik2019,LuzMena2025}. What the coupling adds is that its antisymmetric part is fixed to be the dual
Maxwell field.
\end{itemize}

\paragraph{Maxwell's field as the antisymmetric extrinsic curvature of the brane.} Inverting~\eqref{eq:Kext},
\begin{equation}\label{eq:FofK}
\boxed{\;F_{\mu\nu}\big|_{\rm brane}=-\frac2\alpha\,\big(\hodge_4\mathcal K_{[\,]}\big)_{\mu\nu},\qquad
\nabla^\mu\mathcal K_{[\mu\nu]}=-\frac\alpha2\,(\hodge_4\dd F)_\nu\;}
\end{equation}
The 4D Maxwell field on the brane \emph{is} the antisymmetric part of its extrinsic curvature, and the 4D monopole equation
$\nabla\cdot\mathbf B=4\pi Q\,\delta^3(\vec x)$ is Gauss's law for that curvature: the endpoint of the monopole string is a point source of
$\nabla^\mu\mathcal K_{[\mu\nu]}$. This is the 4D counterpart of the 5D statement~\eqref{eq:monopole}, and it requires no localized terms.
Indeed, $R_{[\mu\nu]}(\Gamma)=-\frac\alpha2(\hodge\dd F)_{\mu\nu}$ throughout the interval, including at the branes, and it vanishes except on the
core of the string. The antisymmetric part of the Einstein--Cartan equations is then satisfied identically, as a consequence of the Noether
identity of local Lorentz invariance.

\paragraph{What matter on the brane sees.} Matter localized on the brane couples to the induced connection~\eqref{eq:indconn}.
\begin{itemize}
\item For the photon zero mode, and for any configuration with $F_{\mu y}=0$ on the brane, the induced connection is torsion-free. In
particular, the monopole's torsion lives in $\mathcal K_{[\mu\nu]}$, i.e.\ in how the brane is embedded, and not in its intrinsic geometry.
This is why bounds on torsion obtained from matter on the brane~\cite{KRT2008} do not constrain it. Free KK modes do not change this:
the Neumann condition gives $E=0$ on the brane for them as well.
\item Where brane currents flow, the boundary condition~\eqref{eq:bcA} makes $E\neq0$ on the brane, and the induced connection acquires
an axial torsion
\begin{equation}\label{eq:contact}
\boxed{\;S^\mu=\alpha E^\mu=\frac{\alpha}{Z}\,j^\mu\qquad(\text{UV brane})\;}
\end{equation}
Brane matter therefore sees an axial torsion proportional to the local electric current density. This is a contact effect,
suppressed by $\alpha/Z$, and it is the only torsion that the gauge sector induces in the intrinsic geometry of the brane. Its size is
estimated in Sec.~\ref{sec:charges4D}: it lies more than twenty orders of magnitude below current bounds.
\end{itemize}

\paragraph{Comparison with Kalb--Ramond torsion in RS.} In the EC--KR model on a Randall--Sundrum background, the zero mode of the
Kalb--Ramond field, identified with torsion, is exponentially suppressed on the visible brane~\cite{MSS2002,Mukhopadhyaya2004}. This has
been proposed as the reason why torsion is not observed while curvature is. Our formulation is the electromagnetic dual of EC--KR
(Sec.~\ref{sec:KR}), but the mechanism here is different and geometric. The torsion of the photon zero mode is not suppressed; its
orthonormal components are the same on every slice. However, it has one leg along $y$, so it enters the brane only through the
extrinsic curvature and leaves the intrinsic connection torsion-free. The components with all indices along the brane, which are the
ones probed by brane matter, are $\Ax^{(4)}=\alpha\,\varepsilon^{(4)}E$, and they vanish for the zero mode. Both results agree that brane
matter is insensitive to bulk torsion, but for different reasons.

\subsection{Mass of the brane monopole}
The energy density of the string, $\sqrt{-g}\,T^t{}_t=-\frac Z2Q^2\sin\theta/r^2$, carries no warp factor. With a core of fixed proper
size $\ell$ on each slice (an assumption, since the core is not resolved), the proper tension $\mathcal T=2\pi ZQ^2/\ell+\mathcal T_{\rm core}$ is
$y$-independent. The energy conjugate to the time of the UV brane, which is the 4D Einstein-frame energy, is
\begin{equation}\label{eq:mass}
M_4=\int_0^{\pi R}\dd y\,e^{-ky}\,\mathcal T=\frac{\mathcal T}{k}\big(1-e^{-\pi kR}\big).
\end{equation}
Two features differ from the KK case (Appendix~\ref{sec:KKbrief}, $M=2\pi L\,\mathcal T$).
\begin{itemize}
\item The mass is \emph{finite} even when the bulk is infinite (the RS2 limit~\cite{RS2}, $M_4\to\mathcal T/k$), although in that limit the
gauge zero mode is not normalizable.
\item It is dominated by the region $y\lesssim1/k$ near the UV brane. Unlike fields localized on the IR brane, the monopole mass is not
redshifted down to the IR scale.
\end{itemize}
\paragraph{Validity of the probe approximation.} With $Q$ fixed by the Dirac condition ($4\pi qQ=2\pi n$) and $q=e_4\sqrt{Z\pi R}$,
the electromagnetic tension is $\mathcal T\simeq n^2/(2e_4^2R\,\ell)$. Neglecting backreaction requires the gravitational length of the string
to be small compared with its core, $\kappa\mathcal T\ll\ell$, i.e.\ $\ell^2\gg n^2\kappa/(2e_4^2R)$. For $\kappa$ and $k$ of the order of
the fundamental scale and $k\pi R\simeq35$, this requires a core a few times larger than the fundamental length. The probe treatment is
therefore marginal, and the backreacted solution is needed for quantitative statements. We define $\kappa=8\pi G_5$; the 4D Planck mass is
fixed by $1/\kappa_4=(1-e^{-2\pi kR})/(2k\kappa)$, with $\kappa_4=8\pi/M_P^2$.

\subsection{Charges and quantization from 5D to 4D}\label{sec:charges4D}
The same electric and magnetic charges appear with three normalizations, summarized in Table~\ref{tab:charges}.
\begin{itemize}
\item The \emph{bare} 5D charges are $q$, which couples as $q\int A$, and $g\equiv\oint_{S^2}F=4\pi Q$.
\item The \emph{canonical} 5D charges refer to $F_c=\sqrt ZF$ (Sec.~\ref{sec:renorm}).
\item The \emph{effective} 4D charges refer to the canonically normalized zero mode $A_c=\sqrt{Z\pi R}\,A$ on the brane.
\end{itemize}
\begin{table}[ht]
\centering
\renewcommand{\arraystretch}{1.3}
\begin{tabular}{lccc}
\toprule
 & electric & magnetic & Dirac condition \\
\midrule
5D bare & $q$ & $g=4\pi Q$ & $q\,g=2\pi n$ \\
5D canonical & $q/\sqrt Z$ & $\sqrt Z\,g$ & $q_c\,g_c=q\,g=2\pi n$ \\
4D effective & $e_4=q/\sqrt{Z\pi R}$ & $g_4=\sqrt{Z\pi R}\,g$ & $e_4\,g_4=q\,g=2\pi n$ \\
\bottomrule
\end{tabular}
\caption{Electric and magnetic charges in the three normalizations, and the Dirac condition in each.}
\label{tab:charges}
\end{table}
The torsion renormalization ($Z$) and the dilution over the interval ($\pi R$) act in opposite directions on electric and magnetic
charges and cancel in the product. The Dirac integer $n$ is therefore the same in 5D and in 4D. A single bulk monopole string fixes the
charge quantum of every charge on the brane, $e_4\in(2\pi/g_4)\mathbb Z$. Because the gauge zero mode is flat, the 4D fine-structure
constant $\alpha_{\rm em}=e_4^2/4\pi=q^2/(4\pi Z\pi R)$ does not depend on the warp factor $k$.

\paragraph{Torsion in 4D variables.} We define the 4D torsion coupling $\alpha_4\equiv\alpha/\sqrt{Z\pi R}$, of mass dimension $-1$. On the
brane, $N=\alpha\hodge_4F=\alpha_4\hodge_4F_c$, so the antisymmetric extrinsic curvature is $\mathcal K_{[\mu\nu]}=\frac{\alpha_4}2(\hodge_4F_c)_{\mu\nu}$.
For the monopole, the orthonormal torsion on the UV brane is $T_{\hat t\hat r\hat y}=\alpha_4B_c$, with $B_c=g_4/(4\pi r^2)$ the canonical
4D magnetic field.
\begin{itemize}
\item For a charge on the brane, the Gauss surface is a hemisphere $S^3_+$ that ends on the brane. By~\eqref{eq:bcA} the whole flux goes
into the bulk, $\int_{S^3_+}\hodge F=q/Z$.
\item The fluxes are
\begin{equation}
\int_{S^3_+}e_a\wedge T^a=\frac{3\alpha q}{Z}=3\alpha_4\,\pi R\,e_4,\qquad \oint_{S^2}\hodge\Ax_{(3)}=-\alpha g=-\alpha_4\,g_4 ,
\end{equation}
and their product obeys~\eqref{eq:fluxquant} with $S^3\to S^3_+$:
\begin{equation}\label{eq:fluxquant4}
\Big(\int_{S^3_+}e_a\wedge T^a\Big)\Big(\oint_{S^2}\hodge\Ax_{(3)}\Big)=-6\pi n\,\frac{\alpha^2}{Z}=-3\pi R\,\alpha_4^2\,e_4g_4=-6\pi n\,\pi R\,\alpha_4^2 .
\end{equation}
\end{itemize}
The magnetic torsion flux is a purely 4D quantity, $\alpha_4g_4$, measured on the brane. The electric one needs the hemisphere in the bulk
and carries the length of the interval.

\paragraph{Size of the 4D torsion coupling and of the contact torsion.} At fixed $c$, $\alpha_4$ is maximal over $\lambda$:
\begin{equation}
\alpha_4\le\sqrt{\frac{\kappa}{6c\,\pi R}}=\sqrt{\frac{\kappa_4(1-e^{-2\pi kR})}{12\,c\,k\pi R}}\simeq\frac{0.25}{M_P\sqrt c}\qquad(k\pi R\simeq35).
\end{equation}
For a brane current $j^\mu=q\,n^\mu$, with $n^\mu$ the number current, the contact torsion~\eqref{eq:contact} is
$S^\mu=\alpha_4\,\pi R\,e_4\,n^\mu$, so
\begin{equation}
|S|\lesssim\frac{8.6}{\sqrt c}\,\frac{e_4\,n}{k\,M_P}\approx10^{-55}\,c^{-1/2}\ {\rm GeV}\times\frac{n}{10^{24}\ {\rm cm}^{-3}}\,\frac{M_P}{k}.
\end{equation}
This should be compared with the bounds of order $10^{-31}$\,GeV on torsion components~\cite{KRT2008}, and ordinary matter has a much
smaller net charge density. The torsion induced by the gauge sector is therefore unobservable on the brane at tree level.

\paragraph{Limitations.} The analysis is in the probe approximation. Including backreaction requires a magnetic black string in the RS
background, whose neutral analogue is known to be unstable and singular at the AdS horizon~\cite{CHR2000}. The monopole core is not
resolved; a smooth core would require a non-Abelian completion.

\section{Discussion}\label{sec:disc}
In five dimensions, the linear coupling $T\cdot\hodge F$ provides a gauge-invariant bridge between Einstein--Cartan torsion and
electromagnetism. It does not identify the $U(1)$ symmetry with any part of the connection: $A_\mu$ remains an independent gauge field.
Through the field equations, however, the dual field strength becomes the axial torsion, $\hodge F=\Ax/\alpha$. The dynamics is that of
Einstein--Maxwell theory with a finitely renormalized coupling, dual to the EC--KR model. The construction geometrizes the electromagnetic
sources:
\begin{itemize}
\item Maxwell's equations are first-order equations for the axial torsion, whose exterior derivative is the electric current and whose
divergence is the magnetic current;
\item electric current $\leftrightarrow$ Nieh--Yan density;
\item magnetic strings $\leftrightarrow$ antisymmetric Riemann--Cartan Ricci curvature, i.e.\ torsion defects;
\item Dirac quantization $\leftrightarrow$ quantization of the product of torsion fluxes.
\end{itemize}
The magnetic black string of 5D Einstein--Maxwell theory is known; what we add is its torsion: an exact hedgehog
$T_{trw}=\alpha Q/r^2$ and a curvature source $R_{[tw]}\propto\delta^3$.

As an application, we chose a brane world over STM and over a plain circle compactification. STM requires a 5D vacuum and cannot
host static monopole strings. The circle requires stabilizing massless scalars and truncating the KK vector. In RS1 on an interval, the
boundary conditions remove those fields, while $\alpha$ stays constant, as the action requires (an orbifold would force $T=\hodge F=0$).
The geometrization then extends to the brane:
\begin{itemize}
\item the connection induced on the brane is torsion-free for the photon zero mode;
\item the 4D Maxwell field is the antisymmetric part of the extrinsic curvature of the brane, $\mathcal K_{[\mu\nu]}=\frac{\alpha_4}{2}\hodge_4F_c$;
\item the 4D monopole equation is Gauss's law for that curvature.
\end{itemize}
This differs from the suppression of Kalb--Ramond torsion found in the RS literature: here torsion is not suppressed but lives in the
embedding. The Dirac integer is the same in 5D and 4D, and the torsion-flux quantization carries over to the brane, where the magnetic
torsion flux is $\alpha_4g_4$. The only torsion in the intrinsic geometry of the brane is a contact term proportional to the local
current, which is far below observational bounds. The warping keeps the monopole mass finite and UV-dominated.

\paragraph{Open problems.}
\begin{enumerate}
\item The backreacted magnetic string in RS, and its stability.
\item A smooth monopole core.
\item Matter with intrinsic spin (fermions), which in EC theory is an additional, independent source of axial torsion and would add further couplings. Together with quantum effects associated with the
Nieh--Yan density, it will be addressed elsewhere.
\end{enumerate}

\paragraph{Code availability.} The Python scripts that reproduce the numerical checks of Appendix~\ref{app:numerics} are available
from the author on reasonable request.

\appendix
\section{Numerical verification}\label{app:numerics}
All identities were verified numerically on generic configurations. These consisted of random non-diagonal metrics with polynomial
dependence on the coordinates, polynomial potentials $A_\mu$, and generic torsion. Connections and curvatures were built from their
definitions, and derivatives were taken with eighth-order central differences. Typical relative errors are $10^{-16}$--$10^{-10}$. The
scripts check:
\begin{itemize}
\item the Hodge identities~\eqref{eq:starF}, Eqs.~\eqref{eq:Rdec} and~\eqref{eq:RicGamma}, and the Nieh--Yan identity~\eqref{eq:NY}
with explicitly computed Riemann--Cartan curvature;
\item the unique solution~\eqref{eq:torsion}, obtained by solving the 50-dimensional linear Cartan system, and the values of $Z$ and
$H=ZF$;
\item the inversion~\eqref{eq:FofT} and the source relations~\eqref{eq:JofT}--\eqref{eq:KofT} for a generic, non-closed $F$ on a generic metric (\texttt{017\_checks\_F\_from\_T.py});
\item Eqs.~\eqref{eq:GGamma}, \eqref{eq:gaussNY} and~\eqref{eq:monopole}, and the KR duality of Sec.~\ref{sec:KR}, including $ZZ_{\rm KR}=1$;
\item the exact solution~\eqref{eq:string} (including $\kappa ZQ^2=\frac32r_+r_-$ and $T_{trw}=\alpha Q/r^2$), the weak-field solution,
and the Einstein-frame metric of Appendix~\ref{sec:KKbrief};
\item for RS1 on the interval (\texttt{017\_checks\_braneworld.py}): the probe monopole solves Maxwell's equations on the warped
background; the torsion components and their warp independence in an orthonormal frame; the warp independence of $\sqrt{-g}T^t{}_t$;
Eq.~\eqref{eq:mass}; and $e_4g_4=4\pi qQ$;
\item with constant $\alpha$, a generic $g_4(x)$ and a generic $y$-dependent $A$ (\texttt{017\_checks\_induced.py}): the induced
connection~\eqref{eq:indconn} on both branes; the generalized extrinsic curvature~\eqref{eq:Kext}; the inversion and the Gauss
law~\eqref{eq:FofK} for a non-closed $F$; the absence of any localized term in $R_{[\mu\nu]}(\Gamma)$ for the zero mode; and the contact
torsion~\eqref{eq:contact};
\item the charge relations of Table~\ref{tab:charges}, the torsion fluxes and their product~\eqref{eq:fluxquant4} in 4D variables, the
identity $T_{\hat t\hat r\hat y}=\alpha_4B_c$, the maximum of $\alpha_4$ over $\lambda$, and the numerical estimate of the contact torsion
(\texttt{017\_checks\_charges.py}).
\end{itemize}
An independent symbolic verification (e.g.\ with xAct or Cadabra) is left for future work.

\section{Kaluza--Klein compactification on $S^1$}\label{sec:KKbrief}
For comparison with Sec.~\ref{sec:brane}, take the coordinate along the string compact, $w\sim w+2\pi L$. A string wrapped on the circle is a point-like monopole in 4D with the same flux
$\oint_{S^2}F$. With $\Phi^2=g_{ww}=f_-$ and the Einstein-frame metric $\tilde g=\Phi g^{(4)}$, the solution~\eqref{eq:string}
becomes the magnetic dilatonic black hole with $a^2=1/3$, $\dd\tilde s^2=-f_+f_-^{1/2}\dd t^2+\dd r^2/(f_+f_-^{1/2})+r^2f_-^{1/2}\dd\Omega^2$,
of mass $2M=r_++\frac12r_-$~\cite{GibbonsMaeda1988,GHS1991}. The 4D couplings are $\kappa=2\pi L\kappa_4$ and $e=q/\sqrt{2\pi LZ}$, and
the monopole mass grows with the size of the circle, $M=2\pi L\,\mathcal T$, where $\mathcal T$ is the string tension. Three features make this realization
less attractive:
\begin{itemize}
\item the dilaton $\Phi$ is massless and makes the 4D coupling position dependent;
\item $A_w$ is a massless Wilson-line scalar;
\item setting the KK vector $g_{\mu w}$ to zero is a truncation, consistent only if $F_{\rho\mu}\nabla^\mu A_w=0$.
\end{itemize}
The warped interval of Sec.~\ref{sec:brane} removes these issues.


\end{document}